%% file: MLG-25-001_temp.tex
\documentclass[11pt,twoside,a4paper,cmspaper,final,collab]{cms-tdr}
\def\svnVersion{2487e60-D}\def\svnDate{2026/12/02}\def\cmsCernNoTag{CERN-EP-2026-289}\def\cmsCernDate{\today}\def\cmsMessage{Submitted to Nature Machine Intelligence}
\begin{document}\cmsNoteHeader{MLG-25-001}

\providecommand{\cmsTable}[1]{\resizebox{\textwidth}{!}{#1}}
\newlength\figWidthFive
\newlength\figWidthSeven
\newlength\figWidthNine
\ifthenelse{\boolean{cms@external}}{%
	\providecommand{\nmiTable}[1]{%
		\resizebox{\linewidth}{!}{%
			\begin{minipage}{\linewidth}%
				#1%
			\end{minipage}%
		}%
	}
	\providecommand{\cmsLeft}{upper\xspace}
	\providecommand{\cmsRight}{lower\xspace}
	\newcommand{\natcap}[1]{\bgroup\bfseries #1\egroup}
	\setlength{\figWidthFive}{0.99\linewidth}
	\setlength{\figWidthSeven}{0.7\linewidth}
	\setlength{\figWidthNine}{0.8\linewidth}
}{
	\providecommand{\nmiTable}[1]{#1}
	\providecommand{\cmsLeft}{left\xspace}
	\providecommand{\cmsRight}{right\xspace}
	\newcommand{\natcap}[1]{#1}
	\setlength{\figWidthFive}{0.6\textwidth}
	\setlength{\figWidthSeven}{0.32\textwidth}
	\setlength{\figWidthNine}{0.57\textwidth}
}
\newcommand{\HLSML}{\texttt{hls4ml}\xspace}
\newcommand{\qkeras}{\textsc{QKeras}\xspace}
\newcommand{\Lreco}{\ensuremath{L_\text{reco}}\xspace}
\newcommand{\DKL}{\ensuremath{D_{\text{KL}}}\xspace}
\newcommand{\pz}{\ensuremath{p_z}\xspace}
\newcommand{\pti}{\ensuremath{p_{\text{T}i}}\xspace}
\newcommand{\pthati}{\ensuremath{\hat{p}_{\text{T}i}}\xspace}
\newcommand{\etai}{\ensuremath{\eta_{i}}\xspace}
\newcommand{\etahati}{\ensuremath{\hat{\eta}_{i}}\xspace}
\newcommand{\ptmisshat}{\ensuremath{\hat{p}_{\text{T}}^{\text{miss}}}\xspace}
\newcommand{\ns}{\unit{ns}}
\newcommand{\MHz}{\unit{MHz}}
\newcommand{\kHz}{\unit{kHz}}
\newcommand{\pb}{\unit{pb}}
\newcommand{\pp}{\ensuremath{\Pp\Pp}\xspace}
\newcommand{\vecmu}{\ensuremath{\vec{\mu}}\xspace}
\newcommand{\vecsigma}{\ensuremath{\vec{\sigma}}\xspace}

\setlength{\emergencystretch}{3em}

\cmsNoteHeader{MLG-25-001}

\title{Nanosecond unsupervised anomaly detection for real-time data selection in the CMS experiment at the CERN LHC}

\date{\today}

\abstract{The first ever deployment of unsupervised anomaly detection algorithms for real-time data selection at the CERN LHC is presented. Two complementary algorithms, AXOL1TL and CICADA, operate within the CMS experiment to identify rare and anomalous collisions without reference to predefined signal hypotheses, preserving sensitivity to unexpected discoveries. During 2024 proton-proton collisions at an energy of 13.6\TeV, more than four billion collision events were selected by these algorithms for permanent storage and analysis. A sub-100\ns inference latency is achieved with the algorithms operating directly on FPGAs at the full 40\MHz LHC collision rate. The hardware-aware design and firmware implementation strategy are described in detail, and performance is evaluated using both simulated benchmark signals and collision data. These results provide a cutting-edge foundation for online model-agnostic data selection through groundbreaking low-latency machine-learning techniques, broadening the discovery reach beyond the limitations of conventional strategies.}

\hypersetup{%
    pdfauthor={CMS Collaboration},%
    pdftitle={Nanosecond unsupervised anomaly detection for real-time data selection in the CMS experiment at the LHC},%
    pdfsubject={CMS},%
    pdfkeywords={CMS, Anomaly Detection, Machine Learning, Trigger}} 

\maketitle

\section{Introduction}
\label{cha:Intro}
This paper demonstrates the first use of machine-learning (ML) based anomaly detection for real-time data selection in hardware at the CERN Large Hadron Collider (LHC)~\cite{Lyndon_Evans_2008}, representing a new paradigm for ultra-fast inference in high-energy physics. The LHC experiments such as the Compact Muon Solenoid (CMS) push the boundaries of conventional data selection and processing, with data rates of up to one petabyte per second~\cite{CMS:2008xjf,CMS:2023gfb}. This makes them a natural proving ground for efficient ML algorithms, which have broad applications in real-time systems and edge devices~\cite{edgeDevices}, including network infrastructure~\cite{networkDevices, programmableSwitches}, manufacturing~\cite{manufacturingDevices}, and spacecraft~\cite{aerospace7110159, optimizingDeepLearningForOnOrbit}.

A central goal of the CMS physics program is the search for new particles, forces, and unexpected phenomena. Such processes are expected to occur only very rarely at the LHC, so very high collision rates must be sustained for extremely unlikely processes to be observed within a realistic data-taking period. After accelerating proton bunches to ultra-relativistic speeds, the LHC collides these bunches within experiments at a maximum rate of 40\MHz~\cite{Lyndon_Evans_2008}. 
Each collision produces detector signals from many particles, and the complete set of measurements recorded for a single bunch crossing (referred to as an event) produces approximately 1.5\unit{MB} of data~\cite{CMS:2008xjf,CMS:2023gfb}, resulting in a total rate of about 60\unit{TB/s}. 
At these rates, the CMS detector cannot read out and store the full information for every event. Instead, it must decide which events to keep within a few microseconds, while the data are temporarily stored in on-detector buffers.
This real-time data selection system is called the trigger.

\begin{figure*}[htbp]
    \centering
        \includegraphics[width=0.95\linewidth]{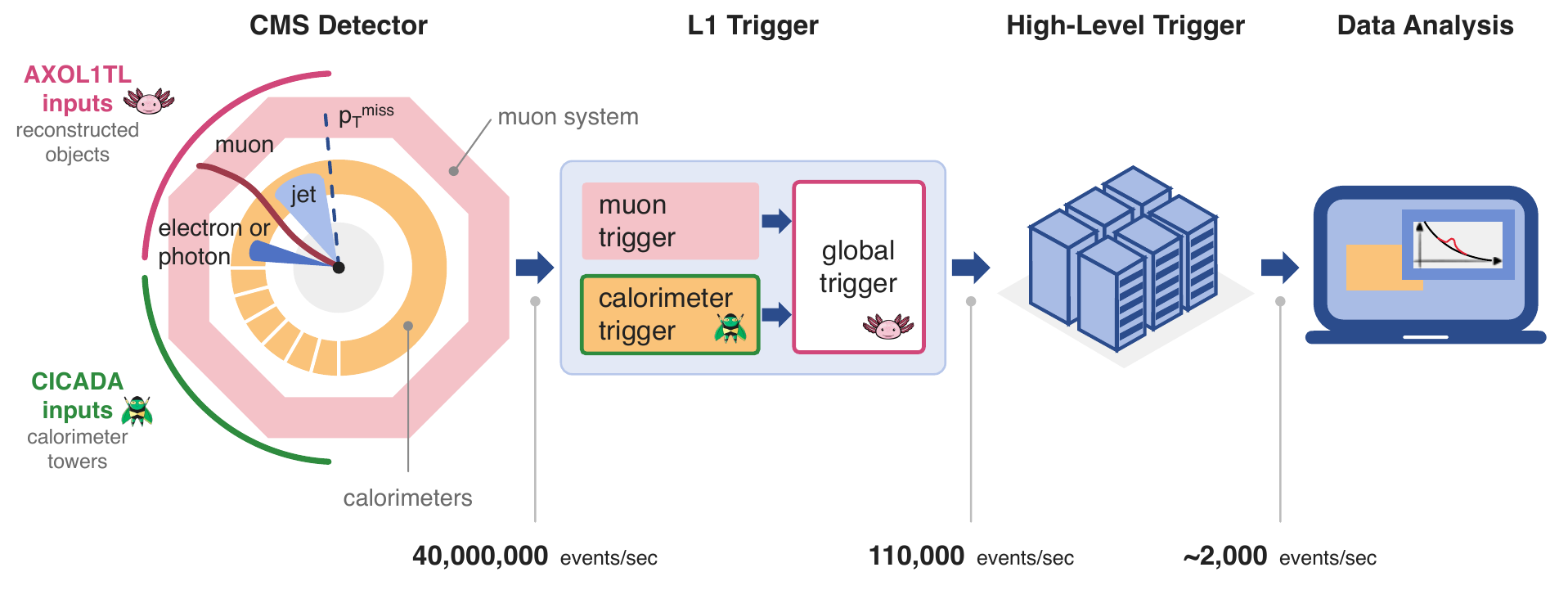}
    \caption{
    \natcap{Diagram of the operation of the CMS detector, trigger, and a typical analysis workflow.}
    The CMS detector diagram (left) shows the different subdetectors and physics objects detected or reconstructed by CMS, such as calorimeter towers, photons, electrons, muons, and jets. The L1 trigger diagram (second from left) shows the component pieces of the L1 trigger. The calorimeter trigger, which takes calorimeter inputs, houses the CICADA algorithm, and the global trigger, which takes fast reconstructions of objects as input, houses the AXOL1TL algorithm. The high-level trigger (second from right) analyzes the full detector readout of events that are selected by the L1 trigger and its outputs are permanently saved for further data analysis (right).
    }
    \label{fig:IntroPanel}
\end{figure*}

The CMS experiment uses a two-stage trigger, as illustrated in Fig.~\ref{fig:IntroPanel}.
The first level (L1) trigger runs on custom field-programmable gate array (FPGA) hardware under a strict latency budget of 3.2\mus as well as stringent constraints on throughput and hardware resources. The L1 trigger has access to a reduced, fast-to-compute representation of the detector response~\cite{CMS:2020cmk,CMS:2016ngn}.
This stage lowers the input rate from 40\MHz to an output rate of $\approx$110\kHz, discarding 99.7\% of collision events in the process.
The second level, known as the high-level trigger (HLT), has access to the full detector readout and performs more detailed reconstruction on a CPU/GPU farm to further reduce the rate before permanent storage~\cite{CMS:2016ngn,CMS:2024aqx}.
This paper focuses on ML algorithms deployed in the L1 trigger.

The CMS L1 trigger primarily relies on fast, human-designed reconstruction pipelines. Detector signals are processed into a small set of high-level features (\eg, particle candidates and energy clusters), and trigger decisions are based on algorithms using thresholds and simple combinations of these reconstructed features~\cite{CMS-TDR-6-1,CMS-TDR-12}.
In this methodology, a search for new physics typically requires prior knowledge of a particular signal hypothesis and the design of a trigger algorithm targeting its expected signature, followed by detailed offline reconstruction and statistical analysis optimized for that same hypothesis. By selecting a tiny fraction of collisions from an otherwise unmanageable data stream, the CMS trigger system has enabled a broad physics program, including the observation of the Higgs boson (\PH)~\cite{higgs_cms,higgs_cms_long,higgs_atlas}, precision measurements of standard model (SM) processes, and stringent constraints on new physics. While powerful, the traditional trigger approach tends to narrow the scope of searches to anticipated particle physics signatures. Despite extensive searches, no evidence for physics beyond the standard model (BSM), such as additional Higgs bosons or dark matter, has been observed to date. Because BSM scenarios are highly diverse, triggers optimized for specific physical models risk missing new physics from unexpected signatures. Any collision rejected during real-time processing is permanently lost, which motivates trigger strategies that broaden the discovery reach beyond predefined signal hypotheses.

To complement existing strategies, ML-driven anomaly detection has gained momentum as a way to search for BSM physics in a model-agnostic manner. Rather than training a classifier to distinguish a specific signal hypothesis, these methods typically learn a compact description of common events and flag deviations as potentially interesting~\cite{Kasieczka:2021tew,Kasieczka_2021,darkmachines,PhysRevLett.132.081801}.
Autoencoder-based anomaly detection has been successfully demonstrated in model-agnostic searches for BSM physics~\cite{PhysRevD.108.052009,cmscollaboration2024modelagnosticsearchdijetresonances}. Beyond offline data analysis, this framing is also particularly attractive for the trigger, where a single scoring function could simultaneously retain sensitivity to many possible new-physics scenarios~\cite{Govorkova:2021hqu,Govorkova_2022}. In practice, using such methods for real-time processing at the hardware trigger level has historically been constrained by tight budgets for latency, throughput, and on-chip resources.

Although simple ML models have been implemented for precise tasks in hardware trigger pipelines for several years~\cite{Low:2289251}, higher capacity anomaly detection algorithms (\eg, autoencoder-style models) have been out of reach until recently.
Advances in compression and implementation techniques of ML models on hardware accelerators such as FPGAs, enabled by tools like \HLSML~\cite{hlsfml,Schulte:2025mai}, have made it possible to translate such models into FPGA firmware targeting hardware triggers. We report the first deployment of anomaly detection models on the hardware-based trigger systems at the LHC, realized within the CMS experiment.

The two anomaly detection algorithms are \emph{anomaly extraction online L1 trigger lightweight} (AXOL1TL) and \emph{calorimeter image convolutional anomaly detection algorithm} (CICADA). The AXOL1TL algorithm operates at the last stage of the hardware trigger, the global trigger, while CICADA applies anomaly detection at an earlier stage (the calorimeter trigger).
The placement of these algorithms in the L1 trigger can be seen in Fig.~\ref{fig:IntroPanel}. Events passing the L1 anomaly detection trigger selections are then passed through the HLT and saved for offline analysis. Further details about these methods are provided in Sections~\ref{sec:AXOL1TL}~and~\ref{sec:CICADA}.

Both algorithms output a per-event anomaly score, interpreted as the degree to which the event characteristics deviate from those of typical collisions, referred to as zero bias events~\cite{CMS:2020cmk}. These events consist of a random sample of CMS collision data collected in 2024 and were used to train both AXOL1TL and CICADA. Events corresponding to unusual SM processes or potential contributions from BSM physics are statistically rare in this dataset and are likely to receive large anomaly scores. For evaluation, a separate zero bias dataset from 2024 is used along with a selection of simulated signal samples. There is further discussion of these datasets in Section~\ref{sec:datasim}.

This paper describes the design, implementation, and deployment of these two algorithms. Their expected and observed performance in 2024 collision data collected by CMS is also reported, including signal sensitivity, complementarity with each other and existing triggers, and operational stability. We demonstrate that ML-based anomaly detection triggers can operate sustainably in a hardware trigger at the LHC, within the 3.2\mus L1 budget at 40\MHz with sub-100\ns latency. In 2024, they collected more than four billion events, including a large sample inaccessible to existing triggers, providing a foundation for model-agnostic data selection at the LHC.

\section{Results}
\label{cha:Results}
The AXOL1TL and CICADA algorithms were first deployed in routine CMS L1 trigger operations during 2024 LHC data taking, processing the full data stream under standard detector conditions. The AXOL1TL algorithm was commissioned in April 2024 and began collecting data in July 2024, while CICADA was deployed in November 2024. The later deployment of CICADA resulted in a smaller dataset, as quantified by the integrated luminosity, which measures the total amount of collision data collected.

We present the first deployment and evaluation of data collected with unsupervised anomaly detection in a live, high-rate trigger environment, including operational stability, firmware latency, resource utilization, and signal efficiency as a function of trigger rate in benchmark samples. 
Section~\ref{sec:datasim} provides more information on these benchmark samples.
The performance and complementarity relative to existing L1 triggers is assessed through the overlap and yield of unique events in 2024 data, where unique events are defined as events that have not passed any L1 selection algorithm other than AXOL1TL or CICADA.

Robust operation in a detector that is actively taking data requires explicit safeguards.
In this work, these are implemented through rate-controlled score thresholds.
For each algorithm, multiple working points (very loose, loose, medium, tight, very tight) define progressively stricter score requirements, with the selected thresholds constrained by the presence of all of the other L1 trigger algorithms in the total $\approx$110\kHz L1 bandwidth~\cite{CMS-TDR-6-1,CMS-TDR-12}.
Unless otherwise mentioned, the evaluation is performed using the medium working point for both triggers.
This working point increases the L1 trigger rate by less than 1\% ($\approx$1\kHz) total when including both AXOL1TL and CICADA.

\subsection{Hardware-aware design enables real-time implementation}
\label{cha:hardware}

For both AXOL1TL and CICADA, hardware-aware model design enables efficient real-time operation while preserving discrimination power. Detailed information about the design and training of these algorithms can be found in Sections~\ref{sec:AXOL1TL} and \ref{sec:CICADA}.
 
Notable design elements of both algorithms make real-time hardware deployment practical. The AXOL1TL algorithm is a variational autoencoder (VAE) operating in the global trigger, where it has access to reconstructed objects from all subsystems of the CMS detector except the tracker.
Rather than deploying the full autoencoder architecture used during training, AXOL1TL uses an encoder-only anomaly metric at inference time based on the Kullback--Leibler (KL) divergence mean~\cite{kingma2022autoencodingvariationalbayes} from the latent space. 

The CICADA algorithm operates earlier in the trigger chain using calorimeter energy deposits prior to object reconstruction, providing access to information before clustering that is unavailable to downstream object-based algorithms such as AXOL1TL. 
The CICADA algorithm uses a two-stage training strategy: a convolutional autoencoder teacher network is first trained to reconstruct energy deposits, and a smaller student network is then trained via knowledge distillation~\cite{pol2023knowledgedistillationanomalydetection} to predict the anomaly score directly. The reduced size and direct-output design of the student model enable efficient firmware synthesis within the available latency budget. 

Both models are implemented on Virtex-7 (XC7VX690T) FPGAs~\cite{xilinx_data_sheet}. AXOL1TL shares resources with existing trigger firmware, whereas CICADA runs on an otherwise unused calorimeter trigger FPGA and can therefore utilize more resources. Resource utilization values and latencies are summarized in Table~\ref{tab:resourceutilization}.

\begin{table}[ht]
    \centering
    \topcaption{\natcap{The full FPGA resource utilization of the anomaly detection models.} Resources include the number and percentage relative to the total available on the FPGA of look-up tables (LUTs) used for general-purpose logic, flip-flop (FF) registers, digital signal processors (DSPs) for multiplication, and block RAMs (BRAMs), which are small high-speed memories.}
    \renewcommand{\arraystretch}{1.3}
    \nmiTable{
    \begin{tabular}{l
                    r @{\,}l
                    r @{\,}l}
        & \multicolumn{2}{c}{AXOL1TL} & \multicolumn{2}{c}{CICADA} \\
        \hline
        \multicolumn{5}{l}{\textit{Model Parameters}} \\[2pt]
        \quad Latency          & \multicolumn{2}{c}{50\ns}         & \multicolumn{2}{c}{81.25\ns} \\
        \quad Clock cycles     & \multicolumn{2}{c}{2} & \multicolumn{2}{c}{13} \\
        \quad Clock frequency     & \multicolumn{2}{c}{40\MHz} & \multicolumn{2}{c}{160\MHz} \\
        
        \quad Number of parameters  & \multicolumn{2}{c}{2\,187}         & \multicolumn{2}{c}{4\,112} \\[4pt]
        \multicolumn{5}{l}{\textit{Resource Usage on Virtex-7 FPGA}} \\[2pt]
        \quad LUT  & 18\,961 & (4.3\%)  & 85\,005\hphantom{.5}  & (19.6\%) \\
        \quad FF   & 424     & (0.05\%) & 119\,509\hphantom{.5} & (14\%)   \\
        \quad BRAM & 0       & (0\%)    & 177.5   & (12\%)   \\
        \quad DSP  & 0       & (0\%)    & 764      & (21\%)   \\
    \end{tabular}
	}
    \label{tab:resourceutilization}
\end{table}

Together, the two algorithms enable anomaly scoring across complementary representations of each event.

\subsection{Physics sensitivity across diverse signatures}
\label{cha:physics}

To evaluate physics sensitivity, AXOL1TL and CICADA are tested on a diverse set of simulated benchmark signals spanning both rare SM and hypothetical BSM signatures. These signatures are expected to be anomalous with respect to the zero bias training data. All samples are processed through a full CMS detector simulation. The effect of additional proton-proton (\pp) collisions within the same or adjacent bunch crossings, called pileup, is simulated and overlaid to reproduce realistic running conditions. In addition to the zero bias dataset, a simulated zero bias sample is used as a reference background to account for differences between data and simulation. Detailed information on the training, evaluation, and benchmark samples can be found in Section~\ref{sec:datasim}.

\begin{figure}[ht]
    \centering
    \includegraphics[width=0.49\textwidth]{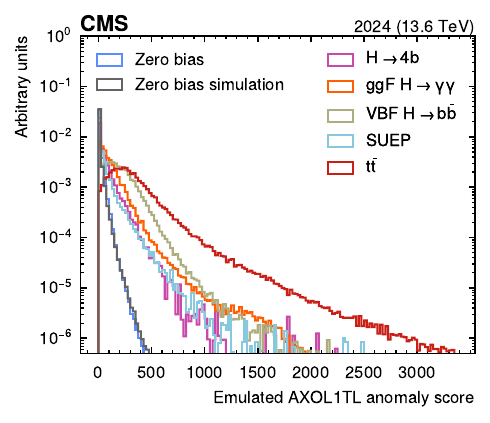}
    \includegraphics[width=0.49\textwidth]{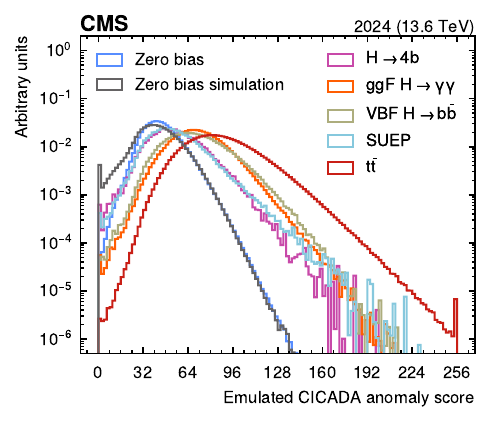}
    \caption{\natcap{The anomaly score distributions for AXOL1TL (\cmsLeft) and CICADA (\cmsRight) evaluated on simulated benchmark signals and zero bias background.} Both the zero bias data (blue) and the simulated zero bias sample (grey) are shown for comparison. The distributions are normalized to unit integral. Emulated scores are computed in software that reproduces the firmware output. Details on these samples can be found in Section~\ref{sec:datasim}.}
    \label{fig:score_signal}
\end{figure}

Both algorithms show clear separation between signal and background events across the benchmark samples (Fig.~\ref{fig:score_signal}). The anomaly score distributions evaluated on independent zero bias data, zero bias simulation, and simulated signals demonstrate strong discriminating power for unsupervised, model-agnostic selection. 

\begin{figure*}[htbp]
    \centering
    \includegraphics[width=0.49\textwidth]{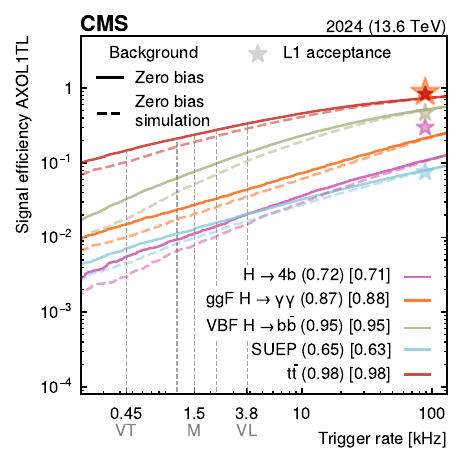}
    \includegraphics[width=0.49\textwidth]{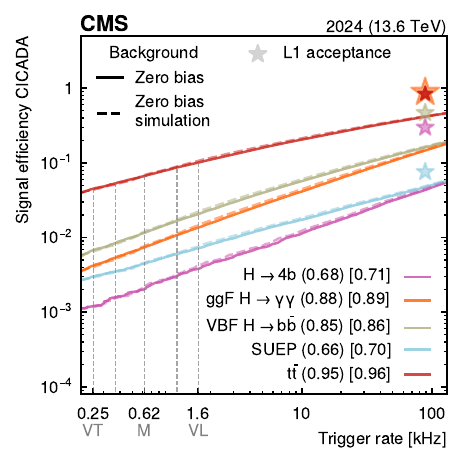}
    \includegraphics[width=0.49\textwidth]{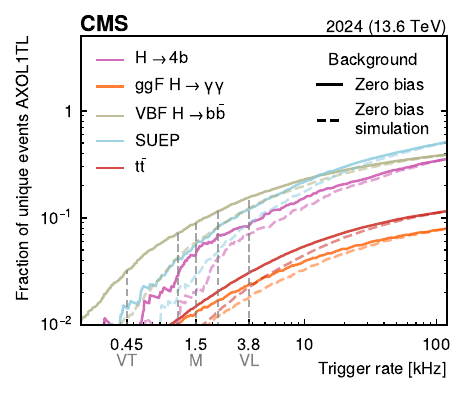}
    \includegraphics[width=0.49\textwidth]{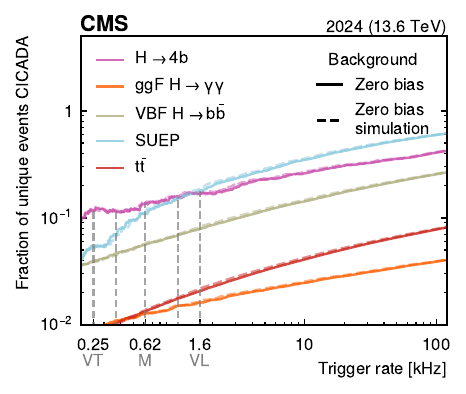}

    \caption{\natcap{Upper: the receiver operating characteristic (ROC) curves for AXOL1TL (left) and CICADA (right) evaluated on benchmark signal samples.} The area under the ROC curve (AUC) is reported for zero bias data in parentheses and zero bias simulation in brackets to reflect the differences between data and simulation. Although the curves are shown as signal efficiency versus trigger rate, the AUC is computed in the standard way, using signal efficiency versus background efficiency. The stars indicate the L1 acceptance, which corresponds to the trigger rate and signal efficiency of the existing L1 system---a logical OR of 141 purpose-built trigger algorithms. The vertical dashed lines from left to right indicate the very tight, tight, medium, loose, and very loose  thresholds at which AXOL1TL and CICADA operate during data taking. \natcap{Lower: the fraction of unique events among those recorded by AXOL1TL (left) and CICADA (right).} Unique events are defined as events where no other L1 selection algorithm selected the events other than AXOL1TL or CICADA.}
    \label{fig:roc_comparison}
\end{figure*}

The receiver operating characteristic (ROC) curves indicate robust performance across signals, with area under the ROC curve (AUC) values ranging from approximately 0.7 for more challenging signatures to nearly 1.0 for easily separated processes (Fig.~\ref{fig:roc_comparison}). 
Expressed in terms of the L1 trigger rate, the ROC curves show that background acceptance, or efficiency at a fixed trigger rate, can be restricted to bandwidth-compatible ranges while maintaining strong signal efficiency across a variety of LHC event topologies. Dashed ROC curves, obtained with zero bias simulation as the background, show comparable performance to using zero bias data as the background, indicating good agreement between data and simulation. For reference, all working points for each trigger algorithm are indicated by vertical dashed lines in Fig.~\ref{fig:roc_comparison}. The benchmark signal acceptance of the anomaly detection algorithms at the L1 trigger rate is comparable to that of the existing L1 trigger system (indicated by stars in Fig.~\ref{fig:roc_comparison}). It is notable that AXOL1TL or CICADA can achieve similar performance to a complex handcrafted logical OR of 141 purpose-built trigger algorithms.

Performance differences between the models reflect their complementary designs. The AXOL1TL algorithm performs slightly better for signals characterized by well-defined, clustered final states, whereas CICADA shows an advantage with a slightly higher AUC for diffuse signatures such as soft unclustered energy patterns (SUEPs)~\cite{Knapen2016:SUEPTrigger}, which are not fully reconstructed into objects. These trends reflect differences in the information available to each algorithm. Figure~\ref{fig:roc_comparison} also shows the unique fraction of events in the benchmark samples, indicating that anomaly-based selections can extend the effective coverage of the L1 trigger. For CICADA, the uniquely selected events are concentrated at high pileup.

\begin{figure*}[htbp]
    \centering
    \includegraphics[width=0.9\textwidth]{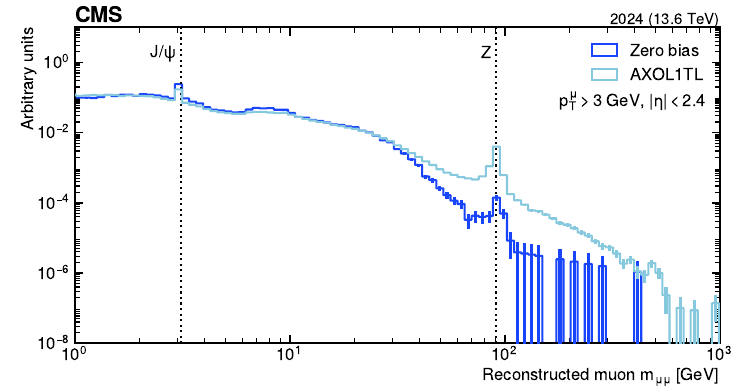}
    \caption{\natcap{The dimuon invariant mass spectrum, demonstrating that the \JPsi meson and \PZ boson SM resonances are visible in AXOL1TL triggered data.} Events triggered by the AXOL1TL (medium working point) and zero bias triggers are shown in light and dark blue, respectively. The \PZ boson, with its higher mass, is more anomalous than the \JPsi meson and is thus selected more effectively by AXOL1TL compared to zero bias data. The distributions are normalized to unit integral. The muon reconstruction method is explained further in Section~\ref{sec:datasim}. This distribution demonstrates sensitivity to known resonances and is not intended as a search. Dedicated statistical analysis would be required for any BSM interpretation.}
    \label{fig:dimumass}
\end{figure*}

To illustrate the physics content of events selected by anomaly-based triggers, Fig.~\ref{fig:dimumass} shows the reconstructed dimuon invariant mass distribution for events collected by the AXOL1TL trigger compared to a zero bias reference sample.
The anomaly trigger captures well-known standard model particle resonances, including the \JPsi meson and \PZ boson, highlighting how unsupervised anomaly-based selections can enrich datasets for downstream physics analyses.

\subsection{Complementarity with existing trigger selections}
\label{cha:triggersystems}

\begin{figure}[h!]
    \centering
    \includegraphics[width=\figWidthFive]{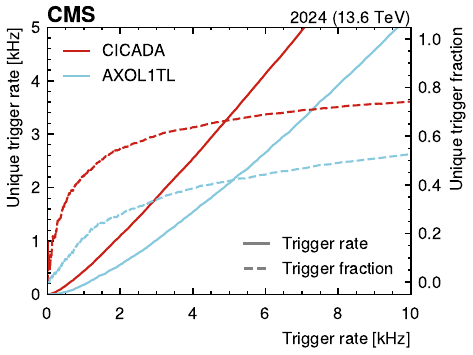}
    \caption{\natcap{The rate of unique events recorded by AXOL1TL and CICADA as a function of their respective trigger rates in zero bias data.} Unique events are defined as events where no other L1 selection algorithm selected the events other than AXOL1TL or CICADA. The dashed lines indicate the fraction of unique events among those recorded by AXOL1TL or CICADA.}
    \label{fig:purevtotal}
\end{figure}

Both the overall rate and the unique rate are evaluated to assess complementarity with the existing L1 trigger algorithms. While anomaly detection is unlikely to outperform standard triggering techniques for targeted physics processes in terms of overall acceptance, it can serve a complementary role and recover events missed by dedicated selections. Figure~\ref{fig:purevtotal} shows that while many anomaly-selected events overlap with existing triggers, a nonnegligible fraction remains unique even at the low trigger rates selected for these algorithms.

To assess the complementarity between the two anomaly detection algorithms, the Pearson correlation coefficient between AXOL1TL and CICADA is measured for several samples, as shown in Table~\ref{tab:correlation}. 
For background-like samples, including zero bias data, the correlation between the two algorithms is relatively low. For more anomalous signal samples, a higher correlation is observed, reflecting their shared sensitivity to the structure of rare events. 
The limited overlap observed in background-like data is consistent with the algorithms' ability to access different inputs and respond to distinct event features. These observations show that AXOL1TL and CICADA provide complementary sensitivity within the L1 trigger, while maintaining overlap for genuinely anomalous events.

\begin{table*}[!th]
    \centering
    \topcaption{\natcap{The Pearson correlation coefficients between emulated AXOL1TL and CICADA scores on zero bias data, simulated zero bias, and simulated benchmark signal samples.} Details on all samples can be found in Section~\ref{sec:datasim}.}
    \renewcommand{\arraystretch}{1.3}
    \begin{tabular}{l r}
        Process & Pearson correlation coefficient \\
        \hline
        \multicolumn{2}{l}{\textit{Background}} \\[2pt]
        \quad Zero bias data (random \pp collisions) & 0.27 \\
        \quad Zero bias simulation (multijet production) & 0.35 \\
        \multicolumn{2}{l}{\textit{SM signal}} \\[2pt]
        \quad Top quark pair (\ttbar) inclusive production & 0.57 \\
        \quad ggF Higgs boson production, $\PH\to\PGg\PGg$ & 0.51 \\
        \quad VBF Higgs boson production, $\PH\to \bbbar$ & 0.43 \\[4pt]
        \multicolumn{2}{l}{\textit{BSM signal }} \\[2pt]
        \quad ggF Higgs boson production, & \multirow{2}{*}{0.54}\\
        \quad \quad $\PH\to2$ long-lived particles (LLPs) ($c\tau=900\mm$)~$\to 4\PQb$ & \\
        \quad SUEP, ggF Higgs boson production, $\PH\to$ dark quarks & \multirow{2}{*}{0.54} \\
        \quad \quad $\to$ dark shower $\to$ dark photons $\to \PGpp\PGpm$ & \\
    \end{tabular}
    \label{tab:correlation}
\end{table*}

\subsection{Stable operation in proton-proton collision data}
\label{cha:operation}

Events recorded by the anomaly triggers during 2024 data taking are analyzed to evaluate their behavior during collisions. Together, the algorithms selected over 4 billion events, collecting almost 740 million events that would have been discarded by conventional triggers.  Details of the collected data are summarized in Table~\ref{tab:collectedlumi}.

\begin{table*}[ht]
    \centering
    \topcaption{\natcap{Recorded integrated luminosity and event counts for data collected with the anomaly triggers during 2024.} The differences in the amount of data collected correspond to differences in deployment times for each of the triggers. The AXOL1TL algorithm was deployed earlier than CICADA. For CICADA, the very tight trigger took data for longer than the medium and tight triggers.}
    \cmsTable{
    \begin{tabular}{@{} lcrr @{}}
            Trigger name & Recorded integrated luminosity & \multicolumn{1}{c}{Number of events} & \multicolumn{1}{c}{Number of unique events} \\
            \hline
            AXOL1TL medium        & 54.7\fbinv                           &  4\,216\,044\,432                         & 737\,540\,705                                 \\
            AXOL1TL tight         & 54.7\fbinv                           & 2\,616\,556\,781                         & 318\,090\,636                                \\
            AXOL1TL very tight        & 54.7\fbinv                           & 948\,343\,856                          & 47\,656\,398                                 \\
            CICADA medium         & 0.59\fbinv                           & 12\,456\,470                          & 2\,158\,581                                 \\
            CICADA tight          & 0.59\fbinv                           & 6\,518\,867                          & 666\,446                                 \\
            CICADA very tight         & 0.95\fbinv                           & 13\,534\,332                          & 3\,453\,197                                 \\
        \end{tabular}
    }
    \label{tab:collectedlumi}
\end{table*}

\begin{figure*}[htb]
    \centering
    \includegraphics[width=0.32\textwidth]{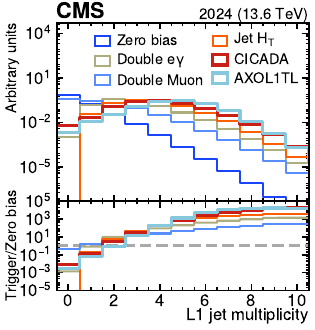}
    \includegraphics[width=0.32\textwidth]{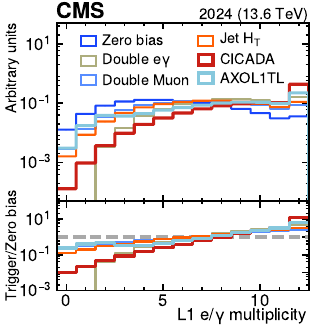}
    \includegraphics[width=0.32\textwidth]{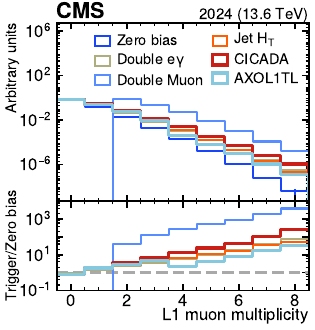}\\
    \includegraphics[width=0.32\textwidth]{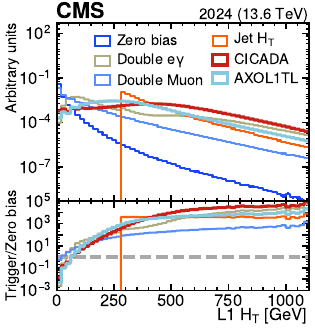}
    \includegraphics[width=0.32\textwidth]{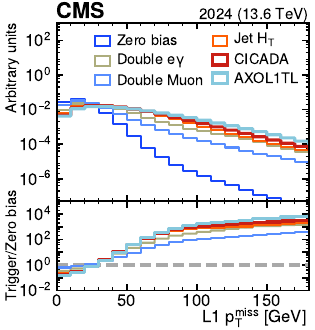}
    \caption{
    \natcap{Distributions of the number of L1 trigger objects (upper) and of L1 \HT and \ptmiss (lower) for events triggered by AXOL1TL and CICADA.} The distributions are normalized to unit integral. Below each distribution is a panel showing the ratio of each trigger to zero bias as a baseline.
   }
    \label{fig:DataProperties}
\end{figure*}

The properties of events collected with the medium working point for the anomaly detection algorithms are shown in Fig.~\ref{fig:DataProperties}, along with other common L1 trigger algorithms, including a trigger algorithm with at least two muons with transverse momentum (\pt) above 15 and 7\GeV (labeled double muon), a trigger algorithm with at least two L1 $\Pe/\PGg$ objects with \pt above 11\GeV (labeled double $\Pe/\PGg$), and a trigger algorithm requiring a scalar sum of the transverse momenta of all L1 jets above 280\GeV (labeled jet \HT).

Distributions of the L1 objects for various triggered events are shown.
In general, the distributions for L1 trigger jets, $\Pe/\PGg$, and muon objects are shifted toward higher multiplicities relative to zero bias data for both algorithms. Similarly, the \HT distribution shows that both algorithms preferentially select events with larger hadronic activity (more jets), with CICADA selecting slightly higher values than AXOL1TL. 
The missing transverse momentum (\ptmiss, an imbalance in detected transverse momentum caused by undetected particles such as neutrinos escaping the detector) distribution is also enhanced for both triggers relative to zero bias data, with AXOL1TL selecting somewhat more events at very high \ptmiss.
Despite being untargeted algorithms, AXOL1TL and CICADA have a broad reach across various L1 trigger objects, with similar and sometimes enhanced sensitivity compared to standard triggers.

\begin{figure}[!ht]
    \centering
    \includegraphics[width=\figWidthSeven]{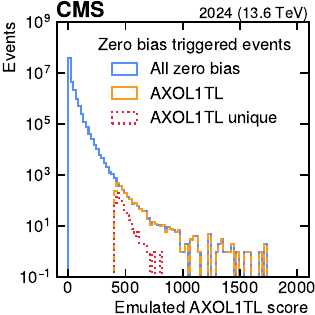}
    \includegraphics[width=\figWidthSeven]{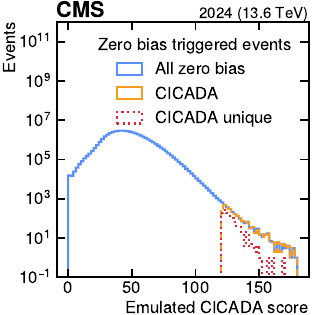}
    \includegraphics[width=\figWidthSeven]{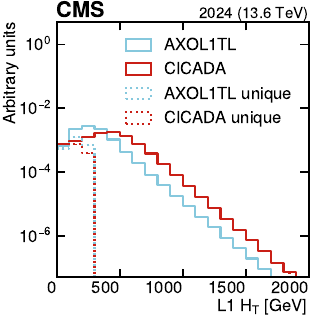}
    \caption{\natcap{Anomaly score distributions for AXOL1TL (\cmsLeft) and CICADA (middle) evaluated on data collected with the zero bias trigger. The normalized distributions of L1 \HT are shown for all events collected by AXOL1TL and CICADA triggers (\cmsRight), along with the distribution of unique events with respect to all other L1 triggers.} The sharp cutoff is due to an existing L1 trigger algorithm that collects all events above an \HT threshold (280\GeV).
    }
    \label{fig:score_data}
\end{figure}

Figure~\ref{fig:score_data} shows the anomaly score distributions in data for all events and unique events selected by AXOL1TL and CICADA compared with zero bias-triggered background events. 
Unique events are concentrated at low anomaly score values, because events with high anomaly scores are typically also selected by existing L1 trigger algorithms, in agreement with traditional event selections. Unique events accepted only by AXOL1TL and CICADA lie largely below the minimum L1 trigger \HT threshold, which is set by the available L1 trigger rate, as shown in Fig.~\ref{fig:score_data}. The anomaly triggers thus recover events missed even by standard minimally biased trigger metrics such as \HT.

\section{Discussion}
\label{cha:Discussion}
This work demonstrates the first sustained operation of unsupervised anomaly detection in the real-time data selection stream of the CMS experiment at the LHC.
During 2024, the two algorithms selected more than four billion collisions, including almost 740 million events that no other L1 trigger algorithm would have recorded and would otherwise have been permanently lost. Inference latencies of 50--81.25\ns, achieved on a continuous terabyte-per-second data stream, place these deployments at an extreme point in the design space of real-time machine learning inference.

Both algorithms are implemented through hardware-aware workflows that translate trained models into FPGA firmware via \HLSML pipelines and employ compression techniques.
These approaches enable sub-microsecond end-to-end integration in the L1 trigger chain.
The continued development of such tools could allow larger, more expressive algorithms with ultra-fast inference to be integrated in the L1 trigger in the future.

Beyond establishing feasibility, a central insight is that anomaly detection at different levels of feature representation in streaming physics data can be complementary. The AXOL1TL model scores a compact, fixed-length feature vector produced by the existing L1 reconstruction. By contrast, CICADA scores an earlier, image-like representation before object formation. Together, the two implementations illustrate a transferable design tradeoff for high-rate systems: anomaly detection with engineered features can be simpler to integrate, monitor, and operate, while anomaly detection with early representations can provide broader coverage at the cost of a larger inference and integration footprint. In the future, anomaly detection algorithms at additional levels of feature representation may preserve sensitivity to an even wider variety of signatures. 

The physics content of the selected data demonstrates that the anomaly scores are physically meaningful; the triggers both reproduce sensitivity to known signatures and recover events inaccessible to conventional selections. Without any resonance hypothesis or explicit mass reconstruction, the AXOL1TL selection recovers known \JPsi and \PZ boson resonances (Fig.~\ref{fig:dimumass}), with the rarer, more anomalous \PZ boson enhanced relative to zero bias data. Moreover, the unique events recovered by both algorithms populate the region below the minimum L1 trigger thresholds (Fig.~\ref{fig:score_data}), demonstrating that the anomaly triggers extend coverage into phase space inaccessible even to minimally biased conventional selections. The resulting sample of uniquely triggered events therefore constitutes a novel dataset, unavailable through any previous trigger strategy, that can seed new searches in downstream data analyses.

Several limitations qualify these results. Because both models are trained on zero bias data collected under specific accelerator and detector conditions, shifts in pileup or detector response can alter the score distributions. This requires continuous monitoring and periodic retraining. In practice, deployment in a live detector was viable because of the safeguards provided by the rate-controlled working points shown in Table~\ref{tab:collectedlumi}. In addition to the operational challenges, the choices of training dataset, input representation, and model architecture each introduce some bias despite the model-agnostic design goal. This is illustrated by the preference towards high-multiplicity, high-\HT, and high-\ptmiss topologies, which typically are already collected by the L1 trigger algorithms. Finally, further analysis of the novel dataset collected by the anomaly detection triggers will be required to draw meaningful physics conclusions. 
These conclusions must be drawn from rigorous statistical analysis of large event samples rather than from individual events, as particle physics processes are inherently quantum mechanical. This type of analysis will be needed to assess whether the collected data contains any evidence of BSM physics.

At the High-Luminosity LHC (HL-LHC), scheduled to begin operation around 2030, the instantaneous luminosity will increase up to 7.5 times the original LHC design value, corresponding to an average of up to 200 simultaneous proton-proton interactions per bunch crossing~\cite{HLLHC}. To cope with these conditions, the CMS L1 trigger will be upgraded to use more detailed detector information, including charged-particle tracks and high-granularity calorimetry, with a maximum L1 latency of 12.5\mus and an L1 bandwidth of up to 750\kHz~\cite{phase2tdr}. This upgrade creates an opportunity for anomaly detection on richer feature representations, using larger models than the current latency budget allows. The hardware-aware codesign demonstrated here, in which representation, architecture, quantization, and firmware are optimized jointly, provides a template for these deployments. Beyond particle physics, the same design considerations apply to other streaming scientific and industrial systems in which data must be selected in real time and rejected data cannot be recovered.

In summary, unsupervised anomaly detection has been deployed for real-time data selection at the LHC for the first time, operating at the full 40\MHz collision rate with inference latencies below 100\ns. Using two algorithms that analyze complementary representations of the collision data, almost 740 million events were recorded that no existing L1 trigger algorithm would have selected, forming a dataset unavailable through any previous trigger strategy. Real-time anomaly detection is thereby established as an operational component of collider data acquisition, enabling a new paradigm for discovery strategies at the LHC. 

\section{Methods}
\label{cha:Methods}

\subsection{The CMS Detector}
The CMS apparatus~\cite{CMS:2008xjf,CMS:2023gfb} is a multipurpose, nearly hermetic detector, designed to trigger on~\cite{CMS:2020cmk,CMS:2016ngn,CMS:2024aqx} and identify electrons, muons, photons, and (charged and neutral) hadrons~\cite{CMS:2020uim,CMS:2018rym,CMS:2014pgm}. A global particle-flow (PF) algorithm~\cite{CMS:2017yfk} reconstructs all individual particles in an event, combining information provided by the all-silicon tracker and by the crystal electromagnetic and brass-scintillator hadron calorimeters, operating inside a 3.8\unit{T} superconducting solenoid, with data from the gas-ionization muon detectors interleaved with the layers of the flux-return yoke outside the solenoid. The reconstructed particles are used to build \PGt leptons, jets, and missing transverse momentum~\cite{CMS:2018jrd,CMS:2016lmd,CMS:2019ctu}. Jets in particular are constructed by clustering PF candidates with the anti-\kt jet clustering algorithm~\cite{Cacciari:2008gp, Cacciari:2011ma}. 

\subsection{Data and simulation}
\label{sec:datasim}
Ten million events from CMS collision data collected in May 2024 are used for training and evaluation. These events were collected with a zero bias trigger, which randomly accepts bunch crossings when stable proton beams are colliding without additional physics-based selection requirements~\cite{CMS:2020cmk}.
This dataset provides an empirical approximation of the distribution of unbiased \pp collisions and is therefore dominated by common SM processes (predominantly soft multijet production). Events with ten or fewer reconstructed \pp interactions inside the detector are omitted to match pileup conditions during stable accelerator operation. A simulated zero bias background sample containing soft multijet production emulates the zero bias data used for training. This sample and all benchmark signal samples were produced via Monte Carlo simulation. The leading-order (LO) event generator \PYTHIA 8.309~\cite{pythia8} was used for the parton shower, hadronization, and underlying event, with the CP5
underlying event tune~\cite{CMS:2019csb}, and the resulting events were processed through a \GEANTfour-based~\cite{Geant} simulation of the CMS detector response. All signal processes were generated at next-to-leading order (NLO) accuracy with \POWHEG v2~\cite{Nason:2004rx,Frixione:2007vw,Alioli:2010xd} using the NNPDF3.1 next-to-NLO accuracy parton distribution functions~\cite{NNPDF:2017mvq}. To simulate the effect of pileup, additional inelastic events were generated and superimposed on the hard-scattering events. In addition, all simulated processes are reweighted such that the pileup distribution in simulation matches that in zero bias data, thus reducing the differences between simulation and data. The zero bias cross section is taken to be 79\unit{mb}, representing the predicted total inelastic \pp cross section at the event generator level.

Benchmark signal models are chosen to evaluate the performance of the anomaly detection triggers across a diverse range of rare SM and BSM signatures. As an SM benchmark, gluon-gluon fusion (ggF) production of the Higgs boson and its subsequent decay into two photons (ggF \PH, $\PH\to\PGg\PGg$) provides a clear low-multiplicity signature in the detector~\cite{higgs_cms,higgs_cms_long}.  Likewise, vector boson fusion (VBF) production of the Higgs boson and its subsequent decay into two bottom quarks (VBF \PH, $\PH\to\bbbar$) provides an SM reference for a more complex event topology with high jet multiplicity~\cite{PhysRevLett.121.121801}. The production cross sections for the ggF \PH, $\PH\to\PGg\PGg$ and VBF \PH, $\PH\to\bbbar$ samples are approximately 0.12 and 2.4\pb, respectively~\cite{Karlberg:2024zxx, LHCHiggsCrossSectionWorkingGroup:2016ypw}. 
Additionally, the SM top quark inclusive pair production (\ttbar) benchmark sample tests sensitivity to events with both high hadronic activity and charged leptons~\cite{JHEP.191.2020}. Its production cross section is approximately 920\pb~\cite{ttbar1, ttbar2, ttbar3}. 

Benchmark samples for BSM physics include exotic decays to long-lived particles (LLPs) and SUEPs as examples of very challenging signatures for conventional trigger algorithms. The LLP benchmark sample features a gluon fusion-produced Higgs boson decaying into a pair of neutral LLPs with a mass of 12\GeV, each of which subsequently decays into a bottom quark-antiquark pair ($\PH\to 2$ LLP $\to 4\PQb$). Because LLPs travel a macroscopic distance before decaying (in this case characterized by a proper decay length of $c\tau = 900\mm$), their decay vertices are displaced from the primary \pp interaction point. This produces displaced tracks and vertices, or delayed energy deposits in the calorimeters, rather than the prompt objects that standard triggers are designed to identify. This makes the sample a useful benchmark for evaluating trigger sensitivity to displaced and delayed signatures that conventional triggers are not optimized to catch. The SUEP sample is a BSM process in which a scalar Higgs mediator decays to a pair of dark quarks, which then produce a dark shower, leading to many low-momentum (``soft''), isotropically distributed particles. These then decay to dark photon pairs, with each dark photon decaying to a pion pair. This results in a final state of many soft particles that do not cluster into well-defined objects, making them largely undetectable by traditional object-based triggers~\cite{Knapen2016:SUEPTrigger, CMS:2024nca}. The production cross sections of these LLP and SUEP samples are set to benchmark values of 13.8 and 1\pb, respectively. Both BSM signal samples were produced at LO using \PYTHIA. 

While events passing the tightest working points of both the AXOL1TL and CICADA algorithms were saved and fully reconstructed offline, the majority of events (passing medium working points) were saved using the CMS HLT data scouting stream~\cite{CMS:2024zhe}. The HLT data scouting stream does not save and reconstruct raw data offline; instead, only reconstructed objects at the trigger level are saved, resulting in smaller event sizes in order to store significantly larger event samples than would be feasible with standard data streams. Muon candidates shown in the dimuon invariant mass distribution presented in Section~\ref{cha:physics} are similarly reconstructed with this HLT data scouting stream.

\subsection{Implementation in firmware}

The deep architectures of autoencoders, regular or variational, do not meet the latency and throughput requirements of the CMS hardware trigger. To enable the deployment, the model must be compressed while preserving its discrimination power.
In Ref.~\cite{Govorkova_2022}, inference for a real-time anomaly detection algorithm using a VAE architecture was demonstrated within 100\ns using a small amount of the FPGA resources.
This was made possible using the \qkeras library~\cite{Coelho:2020zfu} that performs quantization-aware training (QAT), and a software library, \HLSML, that performs an automatic translation of ML models into highly efficient FPGA firmware.
Similar techniques for QAT and synthesis are used for both the AXOL1TL and CICADA algorithms.

\subsection{AXOL1TL}
\label{sec:AXOL1TL}
\subsubsection{Input representation}
The AXOL1TL algorithm operates at the final subsystem of the L1 trigger system, namely the global trigger.
The global trigger receives clustered inputs: jets, taus, electrons/photons (which are not distinguished at the L1 trigger), muons, and energy sums provided by the upstream calorimeter trigger and muon trigger subsystems.
The AXOL1TL model uses the kinematic information of the highest energy, \pt-ordered trigger objects, including up to 10 jets, 4 muons (\PGm), 4 electron/photon  objects ($\Pe/\PGg$), and the event-level \ptmiss as inputs to its model.
The input to AXOL1TL is constructed as a 1-dimensional vector of 56 entries, containing \pt, pseudorapidity ($\eta$, a measure of the angle of a particle relative to the beam axis), and azimuthal angle ($\phi$) of each object (except for \ptmiss, which is defined in the transverse plane and therefore has no $\eta$). For training, events with saturated energy sum values, where the detector readout reached its maximum encodable value, were removed, as were individual objects with saturated transverse momentum. The input data is then normalized using an approximate robust scaling method where the scaling factors and biases are determined based on the $5^{\text{th}}$ and $95^{\text{th}}$ percentiles of the input distribution. 
The scaling is executed as a bit shift operation on hardware.

\subsubsection{Model architecture and training}
The model architecture used for training AXOL1TL is a VAE that learns a comprehensive representation of the entire system by leveraging information from all trigger subsystems.
During training, the output of AXOL1TL is a 1-dimensional vector representing the reconstructed \pt and $\eta$ for each object, omitting the undefined $\eta$ for \ptmiss.
The loss function minimized during training is shown in Eq.~\eqref{eq:vae_loss}:
\begin{equation}
  \mathcal{L} = (1-\beta) \Lreco + \beta \DKL(\vecmu, \vecsigma).
  \label{eq:vae_loss}
\end{equation}
The loss contains a reconstruction loss term, \Lreco, and a KL divergence term, \DKL~\cite{kingma2022autoencodingvariationalbayes}. A value of $\beta=0.15$ is used as the weight for the \DKL term. 

The reconstruction loss function, \Lreco, is a modified mean absolute error loss in the \pt-\pz space, as shown in Eq.~\eqref{eq:axov4_loss}:
\begin{equation}
\begin{aligned}
  \Lreco =& \sum_{i} \left(
  \left| \pti - \pthati \right| + \left| \left(\sinh\etai - \sinh\etahati\right) \pti \right|
  \right)\\
  &+ \left| \ptmiss - \ptmisshat \right|.
  \label{eq:axov4_loss}
\end{aligned}
\end{equation}
The input variables \pt and $\eta$ are transformed into \pt and \pz, with the latter normalized with the same scale factors as the input \pt.
The $\phi$ values of the input objects are excluded from the reconstruction loss, as they were found to have minimal impact on reconstruction quality. Here, \pthati and \etahati are the reconstructed \pt and $\eta$ of the object $i$, for all \PGm, $\Pe/\PGg$, and jet objects.

The KL divergence term, shown in Eq.~\eqref{eq:D_KL}, is used to impose a probabilistic, normally distributed latent space encoding: 
\begin{equation}
  \DKL(\vecmu, \vecsigma) = -\frac{1}{2} \sum_i \left( \log(\sigma_i^2) - \sigma_i^2 - \mu_i^2 +1 \right).
  \label{eq:D_KL}
\end{equation}
Here, \vecmu and \vecsigma are the mean and standard deviation output by the encoder for a given input and $i$ runs over the latent dimensions. 

The encoder consists of three layers with 28, 15, and 8 neurons, respectively. The decoder consists of 4 unquantized layers of size 24, 32, 64, 128 plus a final output layer of the original size 56. The AXOL1TL model architecture is illustrated in Fig.~\ref{fig:model_architectures}. 

\subsubsection{Anomaly score metric}
The latency requirement for the AXOL1TL algorithm, 50\ns, does not allow deploying the full autoencoder.
By leveraging the KL divergence term, which depends solely on variables within the latent space, an anomaly detection metric can be defined using only the encoder and the KL loss, as defined in Eq.~\eqref{eq:D_KL}, such that only the encoder is needed during inference.
Empirically, it was observed that the $\sigma$ term in the KL divergence remained small and did not contribute significantly to the identification of latent space outliers.
Consequently, the AXOL1TL anomaly metric is defined by computing the KL divergence over $i$ latent dimensions with $\sigma$ set to zero:
\begin{equation}
  \text{AXOL1TL score}(\vecmu) = \sum_i \ \mu_i^{2}.
  \label{eq:score}
\end{equation} 

\subsubsection{Model quantization and firmware implementation}
The input features were quantized to a bitwidth of 8 with 6 integer bits, with overflow values clipped between $-32$ and 31.75.
The activation function precision was quantized to a bitwidth of 18 with 8 integer bits. 
The trained \qkeras models were translated into synthesizable C++ using \HLSML, which inserts specialized compiler directives (pragmas) to guide the high-level synthesis process.
The model was subject to constraints imposed by the L1 trigger system, specifically the limited FPGA resource availability and the maximum allowable latency to process every event. This is dictated by the collision frequency, buffer size, and clock speed of the FPGA.

\subsection{CICADA}
\label{sec:CICADA}
\subsubsection{Input representation}
The CICADA algorithm operates within the earliest layer of the calorimeter trigger, calo-layer 1. The calo-layer 1 trigger takes input from the hadronic and electromagnetic calorimeters, which measure energy from particles passing through these detectors.
The calorimeter inputs are organized in the detector as a grid of $72 \times 56$ ($\phi \times \eta$) calorimeter towers where each cell contains calorimeter \ET (transverse energy) deposits.
These calorimeter towers combine the deposits from both calorimeters and are clustered into objects in later stages of the existing trigger system, which are then used to form trigger decisions.
The calo-layer 1 trigger forms a $4\times4$ reduced set of calorimeter regions from the calorimeter towers for a total of $18 \times 14$ regions in $\phi$ and $\eta$, well suited as input for traditional convolutional neural networks.
The detector deposits can be seen in Fig.~\ref{fig:IntroPanel}, and the data flow for CICADA can be seen in Fig.~\ref{fig:model_architectures}.
These inputs have $\abs{\eta} < 3.0$ and $\ET > 1\GeV$.
The use of these inputs from this early stage of the trigger processing allows CICADA to see information about pre-clustering deposits that other triggering algorithms such as AXOL1TL, operating after object clustering, cannot access.

\subsubsection{Model architecture and training}

\begin{figure*}[htbp]
    \centering
    \includegraphics[width=\textwidth]{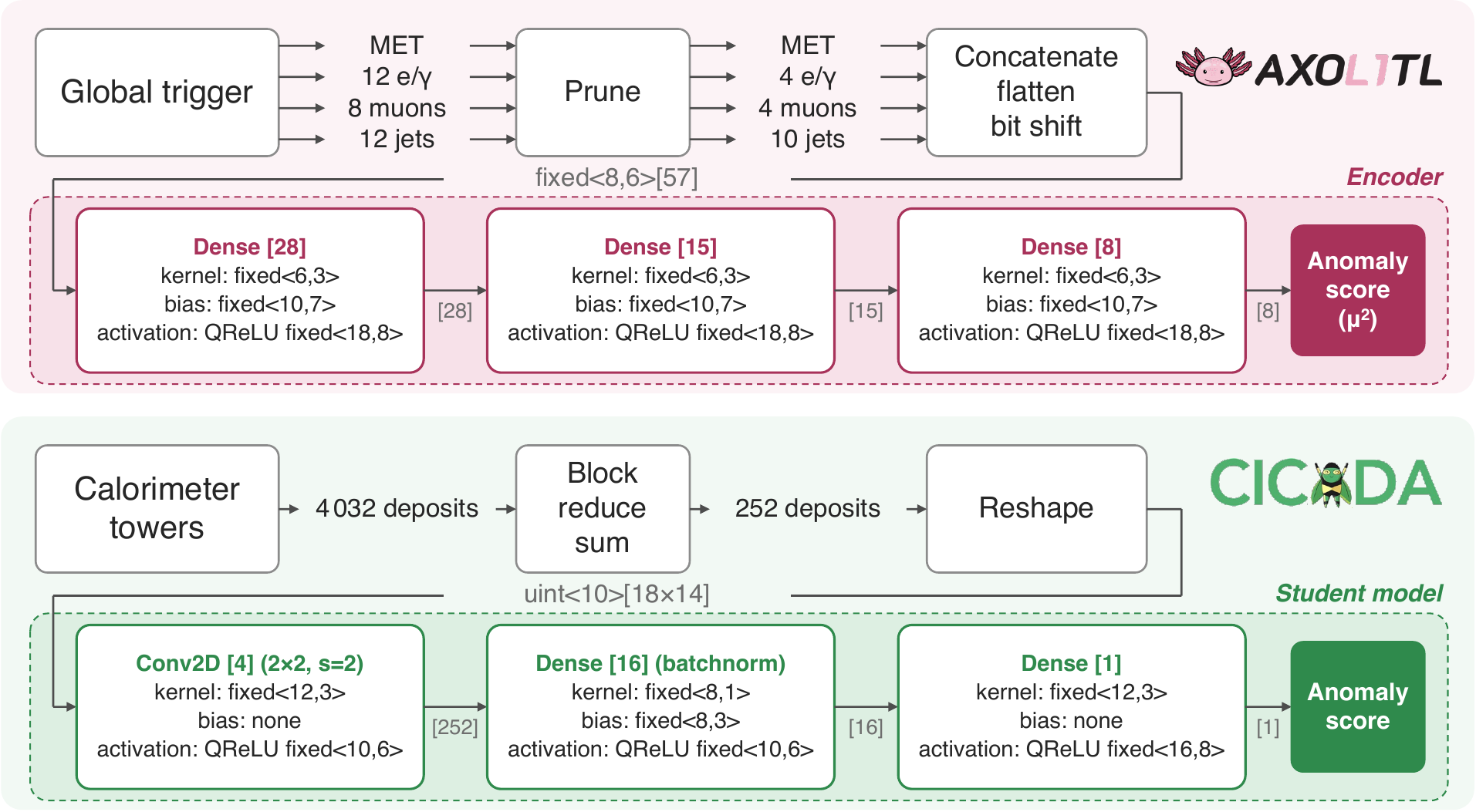}
    \caption{\natcap{Data flow, model architecture, and quantization for the deployed AXOL1TL encoder and CICADA student models.} The AXOL1TL model takes clustered L1 trigger inputs, selects a subset, then uses the $\mu^2$ term of the KL divergence as an output score. The CICADA model clusters energy deposits from 4\,032 calorimeter towers, and the distilled model outputs a single score. The number of nodes per layer is defined in square brackets, and the fixed-point arithmetic is denoted in angle brackets as $\langle a, b \rangle$ where the total bit width is $a$ and the number of integer bits is $b$. Unsigned integer inputs are denoted $\mathrm{uint}\langle a \rangle$.}
    \label{fig:model_architectures}
\end{figure*}

\begin{figure}[htbp]
    \centering
    \includegraphics[width=\figWidthNine]{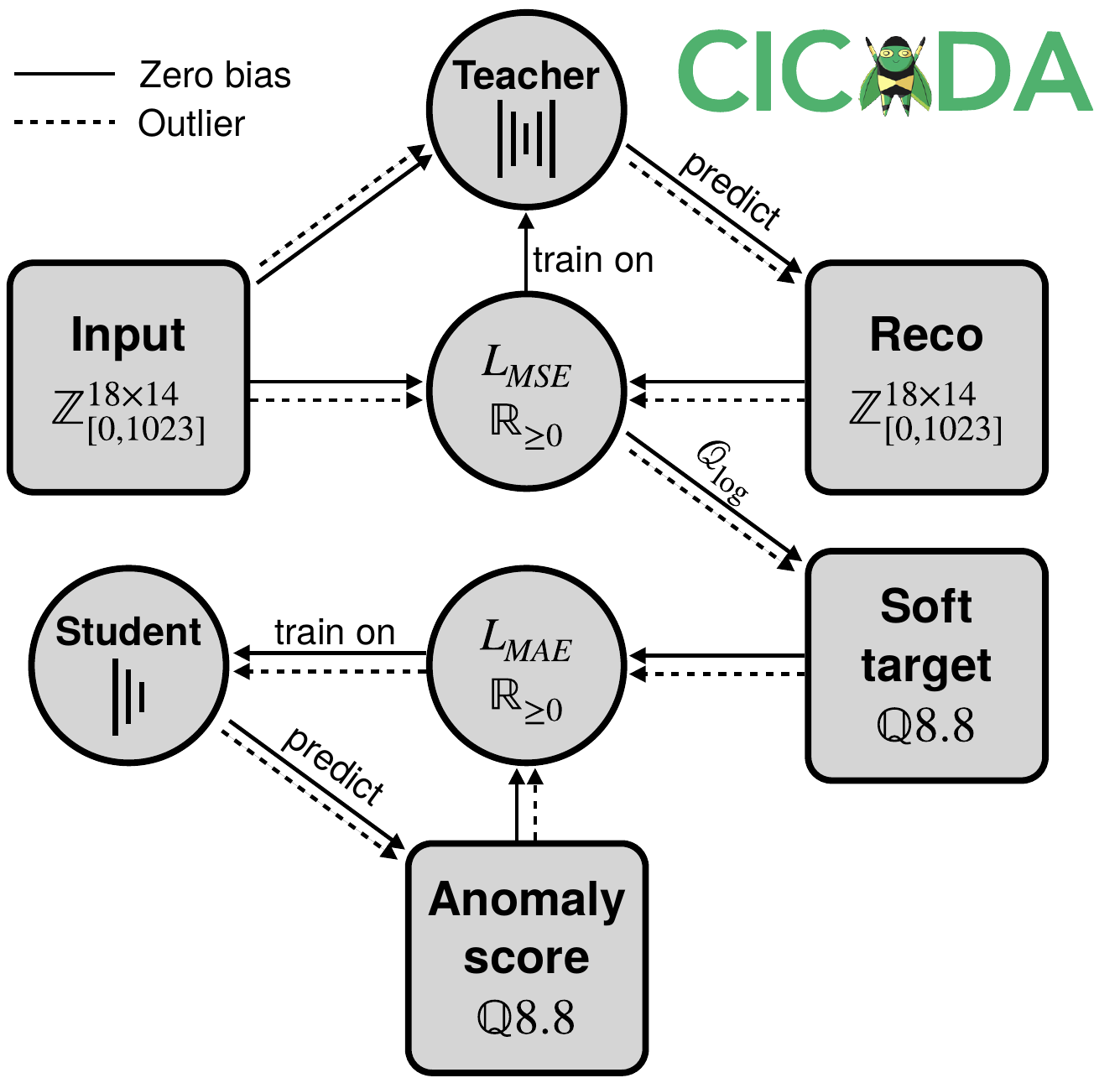}
    \caption{\natcap{The knowledge distillation process for CICADA.} A teacher model (the original autoencoder) is trained and used to produce soft target labels on which the student is trained.}
    \label{fig:knowledgeDistillation}
\end{figure}

The CICADA algorithm uses a two-stage strategy in training.
Initially, a traditional convolutional autoencoder is trained to encode and decode the trigger regions from the detector. A mean squared error (MSE) loss comparing the input and output trigger regions is minimized during training. This first autoencoder model is too large to synthesize into viable firmware at the latency required for use between calo-layer 1 and the global trigger. In addition, the anomaly metric is not a direct output of the network.
It is instead calculated from the decoder output, while the decoded regions themselves are a neural network byproduct. To circumvent both of these problems, a second model is introduced. 
The original autoencoder, the teacher model, is used to generate soft labels, namely the anomaly scores for different events.
A second smaller model, called the student, then takes the original trigger region input and is trained to directly predict these anomaly scores.
This strategy is known as knowledge distillation~\cite{Hinton:2015KD,pol2023knowledgedistillationanomalydetection}, and a brief summary can be seen in Fig.~\ref{fig:knowledgeDistillation}. The reduced size of the student model is viable for synthesis into trigger firmware, with no intermediate decoder outputs required during inference.
The architecture of the student model can be seen in Fig.~\ref{fig:model_architectures}.
The student model consists of three layers: one $2\times2$ convolutional layer consisting of 4 filters, followed by a dense layer of 16 neurons with batch normalization and a final dense layer of one neuron.

\subsubsection{Anomaly score metric}
After training the teacher autoencoder, the MSE loss function serves as the measure of anomalousness of an event, and these MSE values become the soft labels used to supervise the student model. 
To compress these soft labels into the bit space required by the student model, Eq.~\eqref{eq:cicada_quantization} is applied, where $x$ is the MSE loss of the teacher network.
\begin{equation}
  Q_{\log} := \text{round}\left(32 \ln\left( x \right)\right).
  \label{eq:cicada_quantization}
\end{equation}
The logarithm reduces the dynamic range of the targets, which stabilizes the training and allows compression of the student's value range into a smaller bit space. 
The quantization scheme and range of the scores are designed to make best use of the fixed bit width of 16 with 8 integer bits, $\mathbb{Q}_{8.8}$, allowed by the score sent to the global trigger.
Since zero bias data is dominated by low anomaly scores, the final training is supplemented by events with known high anomaly scores to ensure adequate coverage of the high-score regime, in a procedure known as outlier exposure~\cite{Hendrycks:2018OutlierExposure}.

\subsubsection{Model quantization and firmware implementation}
The CICADA student was trained using QAT with \qkeras, allowing for efficient low-precision inference on hardware.
The quantization scheme, optimized through extensive trial and error, varies across layers as illustrated in Fig.~\ref{fig:model_architectures}.
Similar to AXOL1TL, CICADA is transformed into FPGA firmware via an \HLSML pipeline; however, in the case of CICADA, the automatically generated C++ code did not initially satisfy the FPGA constraints.
Manual fine-tuning was required, including the strategic addition of unrolling and pipelining pragmas, to produce a final implementation that met the resource and latency requirements, achieving inference within 13 clock cycles at a 6.25\ns clock period, as shown in Table~\ref{tab:resourceutilization}.

\section{Data availability}
\label{cha:Data_Availability}
The datasets used for training the AXOL1TL and CICADA models are not publicly available.
According to current CMS open access policy, these data may become available after an embargo period through the CERN open data portal at 
\url{https://opendata.cern.ch/}.
Similar datasets, including zero bias data and benchmark signals from earlier running periods, are available through the CERN open data portal and in Ref.~\cite{Govorkova:2021hqu}.
More information on CMS open data policy can be found in the 2020 update of the CMS data preservation, reuse, and open access policy document~\cite{CMSOpenDataPolicy}.

\section{Code availability}
\label{cha:Code_Availability}
The CICADA training pipeline is publicly available~\cite{cicada-training}, as is the \HLSML-generated firmware for AXOL1TL~\cite{axol1tl-firmware} and CICADA~\cite{cicada-firmware}.
\begin{acknowledgments}
We congratulate our colleagues in the CERN accelerator departments for the excellent performance of the LHC and thank the technical and administrative staffs at CERN and at other CMS institutes for their contributions to the success of the CMS effort. In addition, we gratefully acknowledge the computing centres and personnel of the Worldwide LHC Computing Grid and other centres for delivering so effectively the computing infrastructure essential to our analyses. Finally, we acknowledge the enduring support for the construction and operation of the LHC, the CMS detector, and the supporting computing infrastructure provided by the following funding agencies: SC (Armenia), BMFWF and FWF (Austria); FNRS and FWO (Belgium); CNPq, CAPES, FAPERJ, FAPERGS, and FAPESP (Brazil); MES and BNSF (Bulgaria); CERN; CAS, MoST, and NSFC (China); MINCIENCIAS (Colombia); MSES and CSF (Croatia); RIF (Cyprus); SENESCYT (Ecuador); ERC PRG and PSG, TARISTU24-TK10 and MoER TK202 (Estonia); Academy of Finland, MEC, and HIP (Finland); CEA and CNRS/IN2P3 (France); SRNSF (Georgia); BMFTR, DFG, and HGF (Germany); GSRI (Greece); MATE and NKFIH (Hungary); DAE and DST (India); IPM (Iran); SFI (Ireland); INFN (Italy); MSIT and NRF (Republic of Korea); MES (Latvia); LMTLT (Lithuania); MOE and UM (Malaysia); BUAP, CINVESTAV, CONACYT, LNS, SEP, and UASLP-FAI (Mexico); MOS (Montenegro); MBIE (New Zealand); PAEC (Pakistan); MSHE, NSC, and NAWA (Poland); FCT (Portugal);  MESTD (Serbia); MICIU/AEI and PCTI (Spain); MOSTR (Sri Lanka); Swiss Funding Agencies (Switzerland); NSTC (Taiwan); MHESI (Thailand); TUBITAK and TENMAK (T\"{u}rkiye); NASU (Ukraine); STFC (United Kingdom); DOE and NSF (USA).

\begin{sloppypar}
\setlength\emergencystretch{\hsize}
\hyphenation{Rachada-pisek} Individuals have received support from the Marie-Curie programme and the European Research Council and Horizon 2020 Grant, contract Nos.\ 675440, 724704, 752730, 758316, 765710, 824093, 101115353, 101002207, 101001205, and COST Action CA16108 (European Union); the Leventis Foundation; the Alfred P.\ Sloan Foundation; the Alexander von Humboldt Foundation; the Science Committee, project no. 22rl-037 (Armenia); the Fonds pour la Formation \`a la Recherche dans l'Industrie et dans l'Agriculture (FRIA) and Fonds voor Wetenschappelijk Onderzoek contract No. 1228724N (Belgium); the Beijing Municipal Science \& Technology Commission, No. Z191100007219010, the Fundamental Research Funds for the Central Universities, the Ministry of Science and Technology of China under Grant No. 2023YFA1605804, the Natural Science Foundation of China under Grant No. 12535004, and USTC Research Funds of the Double First-Class Initiative No.\ YD2030002017 (China); the Ministry of Education, Youth and Sports (MEYS) of the Czech Republic; the Shota Rustaveli National Science Foundation (Georgia); the Deutsche Forschungsgemeinschaft (DFG), among others, under Germany's Excellence Strategy -- EXC 2121 ``Quantum Universe" -- 390833306, and under project number 400140256 - GRK2497; the Hellenic Foundation for Research and Innovation (HFRI), Project Number 2288 (Greece); the Hungarian Academy of Sciences, the New National Excellence Program - \'UNKP, the NKFIH research grants K 131991, K 138136, K 143460, K 143477, K 147557, K 146913, K 146914, K 147048, TKP2021-NKTA-64, 2026-4.1.1-MISSZI\'{O}K-2026-00005 and 2025-1.1.5-NEMZ\_KI-2025-00004, and MATE KKP and KKPCs Research Excellence and Flagship Research Groups grants (Hungary); the Council of Science and Industrial Research, India; ICSC -- National Research Centre for High Performance Computing, Big Data and Quantum Computing, FAIR -- Future Artificial Intelligence Research, and CUP I53D23001070006 (Mission 4 Component 1), funded by the NextGenerationEU program, the Italian Ministry of University and Research (MUR) under Bando PRIN 2022 -- CUP I53C24002390006, PRIN PRIMULA 2022RBYK7T (Italy); the Latvian Council of Science; the Ministry of Science and Higher Education, project no. 2022/WK/14, and the National Science Centre, contracts Opus 2021/41/B/ST2/01369, 2021/43/B/ST2/01552, 2023/49/B/ST2/03273, and the NAWA contract BPN/PPO/2021/1/00011 (Poland); the Funda\c{c}\~ao para a Ci\^encia e a Tecnologia (Portugal); the National Priorities Research Program by Qatar National Research Fund; MICIU/AEI/10.13039/501100011033, ERDF/EU, ``European Union NextGenerationEU/PRTR", projects PID2022-142604OB-C21, PID2022-139519OB-C21, PID2023-147706NB-I00, PID2023-148896NB-I00, PID2023-146983NB-I00, PID2023-147115NB-I00, PID2023-148418NB-C41, PID2023-148418NB-C42, PID2023-148418NB-C43, PID2023-148418NB-C44, PID2024-158190NB-C22, RYC2021-033305-I, RYC2024-048719-I, CNS2023-144781, CNS2024-154769 and Plan de Ciencia, Tecnolog{\'i}a e Innovaci{\'o}n de Asturias, Spain; the Chulalongkorn Academic into Its 2nd Century Project Advancement Project, the National Science, Research and Innovation Fund program IND\_FF\_68\_369\_2300\_097, and the Program Management Unit for Human Resources \& Institutional Development, Research and Innovation, grant B39G680009 (Thailand); the Eric \& Wendy Schmidt Fund for Strategic Innovation through the CERN Next Generation Triggers project under grant agreement number SIF-2023-004; the Kavli Foundation; the Nvidia Corporation; the SuperMicro Corporation; the Welch Foundation, contract C-1845; and the Weston Havens Foundation (USA).
\end{sloppypar}
\end{acknowledgments}

\bibliography{auto_generated} 
\cleardoublepage \appendix\section{The CMS Collaboration \label{app:collab}}\begin{sloppypar}\hyphenpenalty=5000\widowpenalty=500\clubpenalty=5000\input{MLG-25-001-public-authorlist.tex}\end{sloppypar}
\end{document}

%% file: MLG-25-001-public-authorlist.tex
\cmsinstitute{Yerevan Physics Institute, Yerevan, Armenia}
{\tolerance=6000
A.~Gevorgyan\cmsorcid{0000-0003-2751-9489}, A.~Hayrapetyan, V.~Makarenko\cmsorcid{0000-0002-8406-8605}, A.~Tumasyan\cmsAuthorMark{1}\cmsorcid{0009-0000-0684-6742}
\par}
\cmsinstitute{Marietta Blau Institute for Particle Physics, Vienna, Austria}
{\tolerance=6000
W.~Adam\cmsorcid{0000-0001-9099-4341}, L.~Benato\cmsorcid{0000-0001-5135-7489}, T.~Bergauer\cmsorcid{0000-0002-5786-0293}, M.~Dragicevic\cmsorcid{0000-0003-1967-6783}, S.~Gundacker\cmsorcid{0000-0003-2087-3266}, A.K.~Guven\cmsorcid{0009-0004-5670-5138}, M.~Jeitler\cmsAuthorMark{2}\cmsorcid{0000-0002-5141-9560}, N.~Krammer\cmsorcid{0000-0002-0548-0985}, A.~Li\cmsorcid{0000-0002-4547-116X}, D.~Liko\cmsorcid{0000-0002-3380-473X}, M.~Matthewman, A.~Pfeiffer\cmsorcid{0000-0001-5328-448X}, J.~Schieck\cmsAuthorMark{2}\cmsorcid{0000-0002-1058-8093}, R.~Sch\"{o}fbeck\cmsAuthorMark{2}\cmsorcid{0000-0002-2332-8784}, M.~Shooshtari\cmsorcid{0009-0004-8882-4887}, N.~Van~Den~Bossche\cmsorcid{0000-0003-2973-4991}, W.~Waltenberger\cmsorcid{0000-0002-6215-7228}, C.E.~Wulz\cmsAuthorMark{2}\cmsorcid{0000-0001-9226-5812}
% ...
\par}
$^{1}$Also at Yerevan State University, Yerevan, Armenia\\
$^{2}$Also at Technische Universit\"{a}t Wien, Vienna, Austria\\
% ...
